\documentclass[a4paper, 10pt, twocolumn]{article}
\usepackage[british]{babel}
\usepackage{microtype}
\usepackage{amsmath,amsfonts,amsthm}
\usepackage[svgnames,table]{xcolor}
\definecolor{GammaDarkGreen}{rgb}{0.113,0.278,0.2745}
\definecolor{GammaCharcoal}{rgb}{0.0706, 0.0706, 0.0706}
\definecolor{GammaRed}{HTML}{B71325}
\definecolor{GammaGreen}{HTML}{004846}
\usepackage{booktabs}
\usepackage{lastpage}
\usepackage{graphicx}
\usepackage{enumitem}
\setlist{leftmargin=*,itemsep=0.4ex,parsep=0ex,topsep=0.8ex,partopsep=0ex}
\setlist[itemize]{label=\color{GammaRed}$\triangleright$}
\usepackage{sectsty}
\chapterfont{\normalfont\Large\color{GammaRed}}
\sectionfont{\normalfont\Large\color{GammaRed}}
\subsectionfont{\normalfont\large\color{GammaCharcoal}}
\subsubsectionfont{\normalfont\normalsize\color{GammaGreen}}

\usepackage{subfig}

\usepackage{caption}
\DeclareCaptionLabelFormat{abbrevfig}{\color{GammaRed}Fig.\ #2}
\DeclareCaptionLabelFormat{abbrevtab}{\color{GammaRed}Tab.\ #2}
\usepackage[pdftex]{hyperref}
\pdftrailerid{}
\hypersetup{colorlinks=true,linkcolor=GammaDarkGreen,citecolor=GammaDarkGreen,filecolor=GammaDarkGreen,urlcolor=GammaDarkGreen}

\addto\extrasenglish{%
}

\usepackage{geometry}
\usepackage[utf8]{inputenc}
\usepackage[T1]{fontenc}
\IfFileExists{nimbusmononarrow.sty}{\usepackage{nimbusmononarrow}}{}
\usepackage{tgheros}
\usepackage{sansmath}
\usepackage{fancyhdr}
\usepackage{titling}

\newcommand{\authorstyle}[1]{{\large\color{GammaCharcoal}#1}}
\newcommand{\institution}[1]{{\footnotesize\itshape\color{GammaDarkGreen}#1\/}}

\pretitle{%
    \noindent
    \begin{minipage}[t]{0.63\textwidth}\vspace{20pt}
        \LARGE\color{GammaRed}
}

\posttitle{%
    \end{minipage}%
    \hfill
    \begin{minipage}[t]{0.33\textwidth}\vspace{-50pt}
        \raggedleft
        \includegraphics[width=\linewidth]{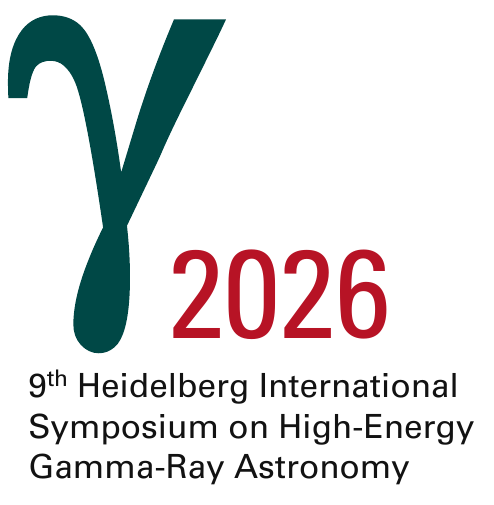}
    \end{minipage}%
}

\preauthor{\color{GammaDarkGreen}}
\postauthor{}
\predate{\begin{flushleft}\large\color{GammaRed}}
\postdate{\par\end{flushleft}}

\usepackage{lettrine}
\usepackage{xstring}
\newcommand{\initial}[1]{\lettrine[lines=2,findent=4pt,nindent=0pt]{\color{GammaRed}\emph{#1}}{}}
\newcommand{\lettrineabstract}[1]{\StrLeft{#1}{1}[\firstletter]\initial{\firstletter}\emph{{\StrGobbleLeft{#1}{1}}}}

\usepackage[backend=bibtex,style=numeric-comp,sorting=none,giveninits=true,citestyle=numeric]{biblatex}
\usepackage[autostyle=true]{csquotes}

\usepackage{amssymb}  

\AtEveryBibitem{\ifentrytype{book}{}{\clearfield{title}}}
\DeclareFieldFormat{pages}{\mkfirstpage[{\mkpageprefix[bookpagination]}]{#1}}

\title{
    Origin and evolution of galactic magnetic fields
}

\author{
    \authorstyle{J.~Schober\textcolor{GammaDarkGreen}{\textsuperscript{1}} }
    \newline\newline
    {\footnotesize
        \textsuperscript{\color{GammaDarkGreen}1}\institution{Argelander-Institut f\"ur Astronomie, Universit\"at Bonn, Auf dem H\"ugel 71, 53121 Bonn, Germany}
    }\\
}

\date{\today}
\newcommand{\website}{\href{https://plan.events.mpg.de/event/543/}{Proceedings of the 9th Heidelberg Gamma-Ray Symposium}}

\DeclareMathAlphabet{\mathbfit}{\encodingdefault}{\sfdefault}{b}{it}  
\DeclareMathAlphabet{\mathbfcal}{OMS}{cmsy}{b}{n}                    
\newcommand{\bB}{\mathbfit{B}}
\newcommand{\bU}{\mathbfit{U}}
\newcommand{\bEMF}{\mathbfcal{E}}
\newcommand{\Rm}{\mathrm{Re}_\mathrm{M}}
\newcommand{\Rmc}{\mathrm{Re}_\mathrm{M,crit}}
\newcommand{\Rey}{\mathrm{Re}}
\newcommand{\Pm}{\mathrm{Pr}_\mathrm{M}}
\newcommand{\mean}[1]{\overline{#1}}

\begin{document}
\sansmath\maketitle
\thispagestyle{fancy}


\lettrineabstract{Magnetic fields are central to gamma-ray astronomy: they regulate the acceleration, confinement, and cooling of the relativistic particles that produce gamma rays. 
In these proceedings, I review the origin and evolution of galactic magnetic fields. 
After summarizing how these fields are observed and modeled, I discuss seed fields, including constraints on fields in cosmic voids from gamma-ray observations of blazars, and show why amplifying seed fields by gravitational compression or differential rotation alone cannot explain the observed fields.
Instead, galactic dynamos convert kinetic energy of turbulence and differential rotation to amplify and organize magnetic fields.
I discuss both small-scale and large-scale dynamos, highlight recent results from analytical theory and numerical simulations, and compare the theory with observational benchmarks.}

\section{Introduction}

Magnetic fields affect gamma-ray sources in several ways. 
Diffusive shock acceleration only works because particles are scattered back and forth across the shock by magnetic fluctuations.
Once accelerated, cosmic rays (CRs) are confined by the Galactic magnetic field, and their transport determines where gamma rays are produced through the decay of neutral pions created in collisions of CRs with interstellar gas. 
For relativistic electrons, the field strength sets the synchrotron losses and hence the ratio of synchrotron to inverse-Compton emission. 
Finally, the arrival directions of ultra-high-energy CRs and the morphology of electromagnetic cascades depend on the magnetic fields along the line of sight.

In the interstellar medium (ISM) of the Milky Way and of nearby spiral galaxies, the magnetic energy density is comparable to the energy densities of turbulence, thermal gas, and CRs \cite{BeckWielebinski2013, Beck2015}. 
The fields are therefore dynamically important. 
They contribute to the pressure support of the gas \cite{BoularesCox1990}, influence the formation of molecular clouds and stars \cite{KrumholzFederrath2019}, and, together with cosmic rays, can help to launch galactic outflows \cite{Girichidis2016}.
Yet, how these fields were generated and amplified to their present strength is still not fully understood.

Sections~\ref{sec:MW} and \ref{sec:galaxies} summarize the observational constraints on the magnetic fields of the Milky Way and of other galaxies.
Section~\ref{sec:seeds} discusses possible seed magnetic fields, and Sec.~\ref{sec:dynamos} describes how different magnetohydrodynamic (MHD) dynamos amplify them.
In Sec.~\ref{sec:benchmarks}, I compare the theory with observations. 
More details can be found in the reviews by \textcite{Beck2015} on observations and in \textcite{BrandenburgNtormousi2023} and \textcite{KorpiLagg2024} on theory and simulations.

\section{Magnetic field of the Milky Way}
\label{sec:MW}

\subsection{Observational tracers}

\begin{figure}
    \centering
    \includegraphics[width=0.835\columnwidth]{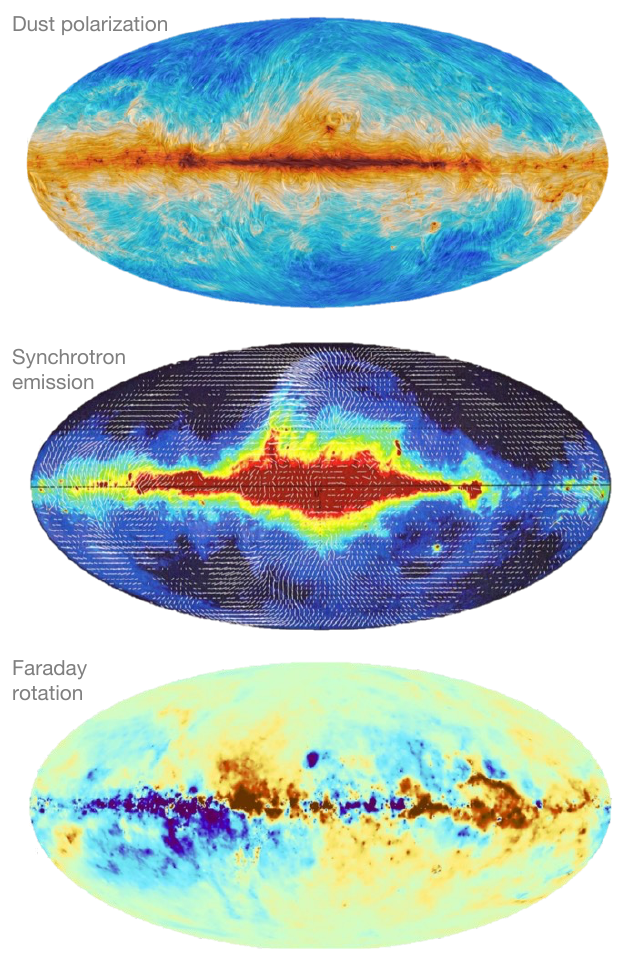}
\caption{All-sky maps of polarized dust emission (\textit{top}; image: ESA and the Planck Collaboration, based on Ref.~\cite{Planck2016}), synchrotron emission at 1.4\,GHz (\textit{middle}; based on Refs.~\cite{Reich1982, Reich2001, Wolleben2006, Testori2008}; image: MPIfR Bonn), and Faraday rotation (\textit{bottom}; Ref.~\cite{Hutschenreuter2022}), which trace the magnetic field of the Milky Way.}

    \label{fig:all-sky}
\end{figure}

Since we are located inside the Galactic disk, the reconstruction of the three-dimensional structure of the Galactic magnetic field is challenging. 
Nevertheless, global models can be constructed by combining three main observational tracers; see Fig.~\ref{fig:all-sky}.

\textit{Polarized dust emission.} 
Elongated dust grains align with their short axis along the magnetic field, so that their thermal emission in the sub-mm range is polarized perpendicular to the field component in the plane of the sky. 
\textit{Planck} has mapped this emission over the full sky \cite{Planck2016}.

\textit{Synchrotron emission.} 
CR electrons spiraling around magnetic field lines emit synchrotron radiation. 
Its total intensity depends on the CR electron density and on the field component perpendicular to the line of sight, and the polarized intensity traces the ordered or anisotropic part of the field. 
All-sky surveys exist at radio frequencies \cite{Reich1982, Reich2001, Wolleben2006, Testori2008}, and WMAP \cite{Bennett2013} and \textit{Planck} \cite{Planck2020} measured polarized synchrotron emission at microwave frequencies.

\textit{Faraday rotation.} 
When polarized radiation passes through a magnetized plasma, its polarization angle is rotated by an amount proportional to the wavelength squared. 
The rotation measure $\mathrm{RM} \propto \int n_\mathrm{e} B_\parallel\,\mathrm{d}l$ depends on the free electron density $n_\mathrm{e}$ and on the line-of-sight field $B_\parallel$. 
Unlike the other two tracers, it is sensitive to the direction of the field. 
\textcite{Hutschenreuter2022} combined the RMs of tens of thousands of extragalactic sources into a map of the Galactic Faraday sky.

Each tracer measures an integral along the line of sight, weighted with a density (dust, CR electrons, or free electrons) that is itself uncertain. 
Combining the tracers helps, as does distance information from pulsars, starlight polarization, or Faraday tomography.

\subsection{Ingredients of Galactic field models}

\begin{figure}
    \centering
    \includegraphics[width=\columnwidth]{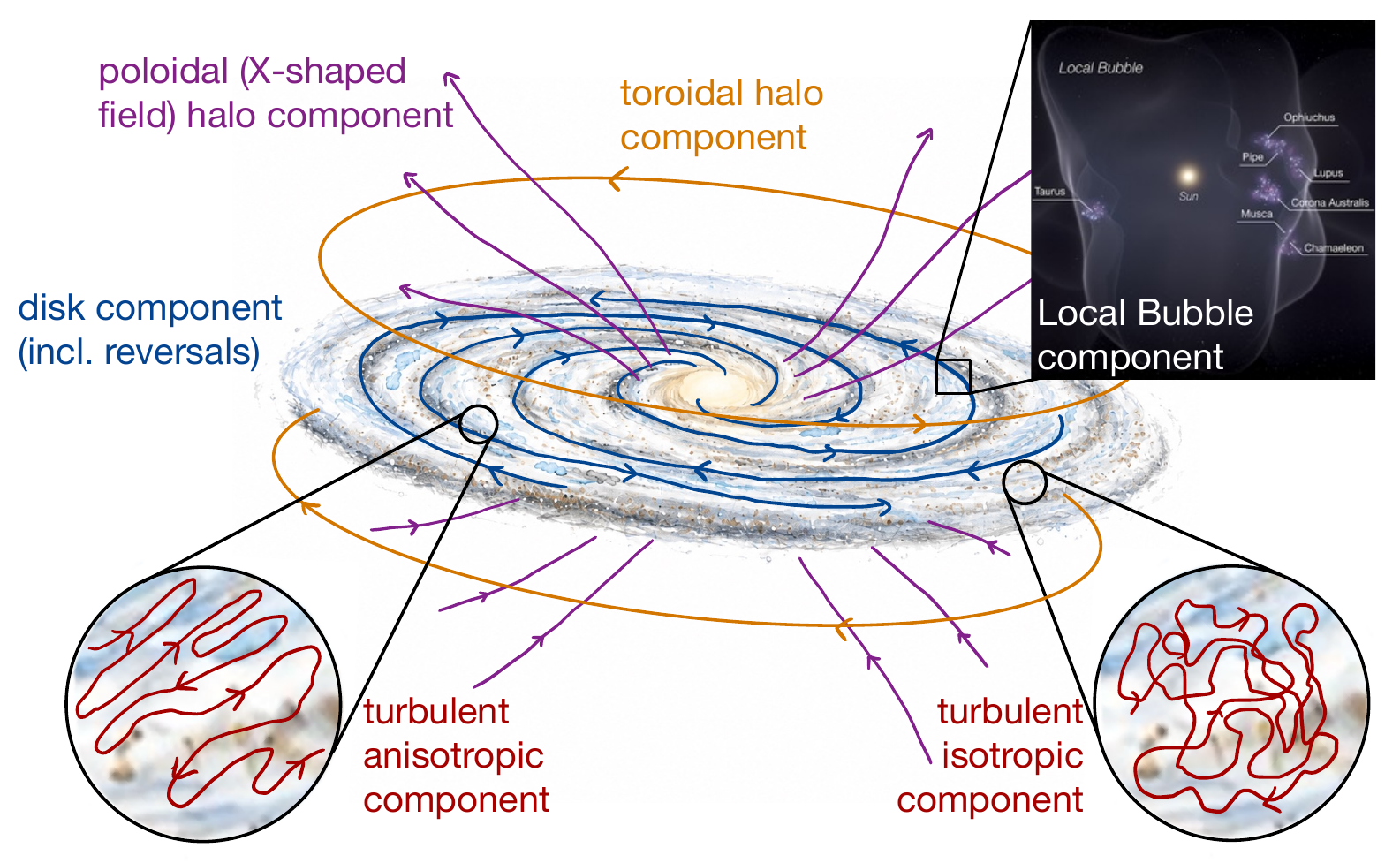}
    \caption{Sketch of the typical components of global models of the Milky Way magnetic field: disk field with reversals, toroidal and poloidal (X-shaped) halo fields, isotropic and anisotropic turbulent fields, and the field of the Local Bubble. [Local Bubble inset adapted from a CfA illustration accompanying Ref.~\cite{Zucker2022}.]}
    \label{fig:MW_models}
\end{figure}

Most global Galactic magnetic field models are built from the components sketched in Fig.~\ref{fig:MW_models}. 
The disk field roughly follows the spiral arms and can have one or more reversals. 
In the halo, there is a toroidal component, with opposite directions above and 
below the plane, and a poloidal component, which is often modeled as an 
X-shaped field similar to those seen in edge-on galaxies. 
Many models also include a turbulent field, which can be isotropic or anisotropic (e.g.~striated), 
and some recent models add the field in the shell of the Local Bubble around the Sun.

\subsection{Common models}

The parameters of these components are usually determined by forward fitting. 
One assumes models for the distributions of free electrons and CRs, computes synthetic RM, synchrotron, and sometimes dust maps for a parametrized field $\bB(r, \phi, z)$, and fits them to the data. 
Table~\ref{tab:MW_models} lists some widely used models.

\begin{table*}
    \centering
    \small
    \begin{tabular}{|p{2.8cm}|p{3.7cm}|p{4.1cm}|p{4.4cm}|}
        \hline
        \rowcolor{lightgray}
        \textbf{Model} & \textbf{Observational data} & \textbf{Components fitted} & \textbf{Highlights} \\
        \hline \hline
        \textcite{Sun2008}; \textcite{SunReich2010} & Extragalactic RMs + radio synchrotron maps & 3D disk + halo; coherent + random fields & Early full-sky forward model; halo parameters revised in 2010 \\
        \hline
        \textcite{JanssonFarrar2012a, JanssonFarrar2012b} & $\approx$40\,000 extragalactic RMs + WMAP $I$, $Q$, $U$ & Spiral disk + toroidal halo + X-field; random + striated fields & Widely used all-sky reference model \\
        \hline
        \textcite{Jaffe2010}, and follow-up work & Plane RMs + synchrotron; dust comparison & 2D spiral arms; coherent + random + ordered-random fields & Separates field components, but restricted to the Galactic plane \\
        \hline
        \textcite{UngerFarrar2024} & Updated extragalactic RMs + WMAP/\textit{Planck} $Q$, $U$ & Divergence-free coherent disk + halo models & Model suite designed to assess systematic uncertainties \\
        \hline
        \textcite{Korochkin2025} & Updated extragalactic RMs + WMAP $Q$, $U$ & Disk + toroidal/X-shaped halo + Local Bubble & Models the Fan Region explicitly; little striation required in preferred setup \\
        \hline
    \end{tabular}
    \caption{Commonly used global models of the Milky Way magnetic field.}
    \label{tab:MW_models}
\end{table*}

The models agree on a local field strength of a few $\mu$G and on a reversal inside the solar circle. 
They disagree on the total number of reversals, on the halo field, and on how important the turbulent and striated components are. \textcite{UngerFarrar2024} showed that the differences between plausible models are often larger than the statistical fit uncertainties. 
For gamma-ray and CR applications, e.g.~back-tracing ultra-high-energy CRs, it is therefore worth applying more than one Galactic magnetic field model.

\section{Magnetic fields in other galaxies}
\label{sec:galaxies}

\subsection{Galaxies in the present-day Universe}

Observations of external galaxies provide the face-on and edge-on perspectives that are inaccessible for the Milky Way. 
Radio observations show magnetic fields in virtually all star-forming galaxies \cite{Beck2001, Beck2015}. 
Total field strengths are typically about 10\,$\mu$G, 20--30\,$\mu$G in the spiral arms of gas-rich galaxies, and above 100\,$\mu$G in starburst nuclei.

Polarized synchrotron emission shows that the ordered field often has a spiral pattern, as in M51, M83, or NGC~7331. 
In some galaxies, such as NGC~6946, the ordered field is strongest between the optical arms (magnetic arms). 
Flocculent galaxies also have spiral fields, so spiral density waves are not needed to produce them. 
In barred and interacting galaxies such as NGC~3627, non-circular gas flows shape the field. 
Magnetic pitch angles are typically 10--40$^\circ$ and similar to, though not always the same as, the pitch angles of the material arms \cite{VanEck2015}.
Edge-on galaxies have extended magnetized halos with X-shaped fields \cite{Krause2020}, which are linked to outflows driven by star formation. 

Magnetic fields in quiescent elliptical galaxies are more difficult to probe, because these galaxies lack bright polarized emission and the only available tracer is weak Faraday rotation of background sources. 
The observed signatures are consistent with turbulent fields generated by a small-scale dynamo \cite{Seta2021}.

\subsection{Galaxies in the early Universe}

If galactic magnetic fields were amplified only slowly, young galaxies would be expected to be weakly magnetized. Observations of distant galaxies therefore provide a direct test of dynamo models. 
Using Faraday rotation of a strongly lensed background quasar, \textcite{Mao2017} made the first detection of a coherent $\mu$G magnetic field in an individual galaxy at cosmological distance ($z = 0.44$, about 5\,Gyr ago).

\textcite{Geach2023} probed even earlier times: with ALMA, they detected polarized dust emission from a gravitationally lensed, dusty star-forming galaxy at $z = 2.6$, when the Universe was about 2.5\,Gyr old. The polarization pattern reveals a magnetic field that is ordered on kpc scales, with an estimated strength of up to several hundred $\mu$G. A similar detection in a lensed galaxy at $z = 5.6$, only about 1\,Gyr after the Big Bang, shows that kpc-scale ordered fields were present even earlier; in this case, a merger is favored as the origin of the ordering \cite{Chen2024}. 

Dust polarization, however, constrains only the orientation of the field in the plane of the sky and cannot distinguish a coherent large-scale field from an anisotropic turbulent one. 
Moreover, in strong, anisotropic radiation fields, grains can align with the direction of the radiation rather than with the magnetic field \cite{LazarianHoang2007, Andersson2015}, which may be relevant in intensely star-forming galaxies. 

Together, these detections open a new window onto the early growth of galactic magnetic fields. They show that ordered fields were already in place within about 1\,Gyr after the Big Bang and therefore set strong constraints on how fast galactic dynamos must operate. What these observations imply for dynamo theory is discussed in Sec.~\ref{sec:benchmarks}.

\section{Seed magnetic fields}
\label{sec:seeds}

\subsection{Cosmological versus astrophysical seeds}

The evolution equation of the magnetic field $\bB$ in MHD, the induction equation
\begin{equation}
    \frac{\partial \bB}{\partial t} = \nabla \times \left( \bU \times \bB - \eta \nabla \times \bB \right),
    \label{eq:induction}
\end{equation}
where $\bU$ is the velocity field and $\eta$ is the magnetic diffusivity, has the trivial solution $\bB = \mathbfit{0}$: a field that is initially zero remains zero. 
Any magnetic field amplification within MHD therefore requires a nonzero seed magnetic field, which must be generated by processes not contained in Eq.~\eqref{eq:induction}.

\textit{Cosmological seeds} are produced in the early Universe, for example during inflation \cite{TurnerWidrow1988, Ratra1992} or during phase transitions such as the electroweak or QCD transition \cite{Hogan1983, Sigl1997}. 
Fields from inflation can be coherent on very large scales, whereas fields from phase transitions are initially limited to the horizon scale at the time of the transition. 
If there is an asymmetry between left- and right-handed fermions in the early Universe plasma, helical magnetic fields can be amplified by the chiral plasma instability \cite{JoyceShaposhnikov1997, GargSchober2026}, as long as the asymmetry is not erased by chirality-flipping processes. Later, the fields evolve in decaying MHD turbulence, in which magnetic helicity conservation drives an inverse transfer of magnetic energy to larger scales \cite{Kahniashvili2013}.

\textit{Astrophysical seeds} are produced during structure formation by effects beyond single-fluid MHD, such as the different dynamics of electrons and ions or kinetic plasma instabilities.
A classic example is the Biermann battery \cite{Biermann1950}, which works wherever the gradients of electron density and electron pressure are not parallel, for instance in ionization fronts and shocks. Radiation-driven batteries \cite{DurriveLanger2015} and plasma instabilities such as the Weibel instability \cite{Zhou2024} are other options. 
Biermann seeds are weak, typically $10^{-20}$--$10^{-18}$\,G, and they are produced only locally.

\subsection{Constraints from gamma-ray observations of voids}

Gamma-ray observations of blazars constrain magnetic fields in cosmic voids, where astrophysical processes are expected to have had little influence. 
TeV photons from distant blazars produce electron--positron pairs through interactions with the extragalactic background light, typically a few tens of Mpc from the source. The pairs inverse-Compton scatter CMB photons to GeV energies. A magnetic field in the void deflects the pairs, so that the GeV cascade emission is spread into an extended halo, delayed in time, and diluted. 
By comparing models of this cascade emission with \textit{Fermi}-LAT upper limits, \textcite{NeronovVovk2010} derived $B \gtrsim 3 \times 10^{-16}$\,G for correlation lengths $\gtrsim 1$\,Mpc; a combined \textit{Fermi}-LAT and H.E.S.S. analysis has since raised this to $B > 7.1 \times 10^{-16}$\,G for a coherence length of 1 Mpc \cite{HESSFermi2023}.


Plasma instabilities have been proposed to drain the pair beams instead \cite{Broderick2012}, but a laboratory analog at CERN showed that the instability is suppressed for beams that are not perfectly collimated or monochromatic \cite{Arrowsmith2025}. 
The void fields are commonly attributed to a cosmological origin, but they could also arise from the superposed dipolar or quadrupolar fields of galaxies inside and around voids \cite{LarkEtAl2025}, although whether galactic fields extend that far is currently debated and depends strongly on the exact values of different plasma parameters in voids \cite{Ghosh2025, SellerSigl2026, LarkEtAl2026}.

\subsection{Compression and winding of seed fields}

\textit{Gravitational compression.} 
With flux freezing, a seed magnetic field in a spherically collapsing cloud grows as $B \propto \rho^{2/3}$, where $\rho$ is the density.
For a primordial field below the CMB upper limit of about 1\,nG (comoving), compression to galactic densities gives fields that are orders of magnitude below the observed $\mu$G values, unless the seed is close to that limit. 
Compression also does not produce a spiral field or the observed mix of turbulent and ordered fields.

\begin{figure*}
    \centering
    \includegraphics[width=\linewidth]{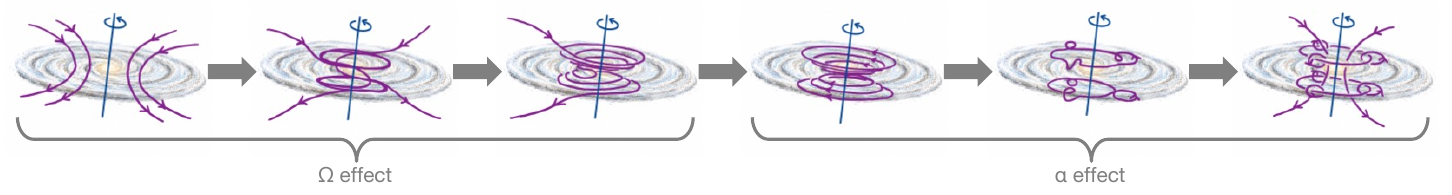}
    \caption{Schematic of the large-scale dynamo in a galaxy. Differential rotation ($\Omega$ effect) and helical, supernova-driven turbulence ($\alpha$ effect) together form an $\alpha\Omega$ dynamo.}
    \label{fig:LSD}
\end{figure*}

\textit{Winding up by differential rotation.} 
Differential rotation stretches a poloidal field into a toroidal one. 
After a few rotations, however, the field is wound up much more tightly than observed \cite{BrandenburgNtormousi2023}. 
A uniform primordial field would also end up as a bisymmetric spiral, whose direction alternates with azimuth and which would produce a double-periodic RM pattern. 
Most galaxies instead show axisymmetric fields, in some cases with weaker higher modes \cite{BeckWielebinski2013}. 

Explaining the observed fields therefore requires a mechanism that actively amplifies and orders them. The leading candidate for such a mechanism is the MHD dynamo.

\section{MHD dynamos}
\label{sec:dynamos}

A dynamo converts the kinetic energy of a conducting fluid into magnetic energy. 
The evolution of the field is governed by the induction equation~\eqref{eq:induction}, and whether and how the field is amplified depends on the properties of the velocity field $\bU$ and on the relative importance of induction and diffusion. 
The latter is measured by the magnetic Reynolds number $\Rm = U_L L/\eta$, the ratio of the two terms on the right-hand side of Eq.~\eqref{eq:induction}, where $U_L$ and $L$ are characteristic velocity and length scales. 
Analogously, the hydrodynamic Reynolds number $\Rey = U_L L/\nu$ involves the viscosity $\nu$, and their ratio $\Pm = \Rm/\Rey$ is the magnetic Prandtl number. 
In the ISM, $\Rm$ and $\Rey$ are huge, and also $\Pm \gg 1$ in most phases.

In galaxies, two types of dynamos are relevant. 
The \textit{large-scale} (or \textit{mean-field}) dynamo typically requires rotation, shear, and helical turbulence and produces fields that are coherent on scales larger than the forcing scale of turbulence. 
The \textit{small-scale} (or \textit{fluctuation}) dynamo also works in non-helical turbulence and amplifies random fields on the forcing scale and below.

\subsection{Large-scale dynamo}

Differential rotation stretches the poloidal field into a toroidal field; this is the $\Omega$ effect. 
For a dynamo, the poloidal field also has to be regenerated from a toroidal field. 
\textcite{Parker1955} showed that helical turbulence in a rotating, stratified disk can do this by lifting and twisting loops of field. This is the $\alpha$ effect, and together with differential rotation it gives the $\alpha\Omega$ dynamo (Fig.~\ref{fig:LSD}).

\subsubsection{Mean-field theory and transport coefficients}

In mean-field theory, the fields are split into mean and fluctuating parts, $\bB = \mean{\bB} + \boldsymbol{b}$ and $\bU = \mean{\bU} + \boldsymbol{u}$. Averaging Eq.~\eqref{eq:induction} gives
\begin{equation}
    \frac{\partial \mean{\bB}}{\partial t} = \nabla \times \left( \mean{\bU} \times \mean{\bB} + \bEMF - \eta \nabla \times \mean{\bB} \right),
\end{equation}
where $\bEMF = \mean{\boldsymbol{u} \times \boldsymbol{b}}$ is the mean electromotive force (EMF). To close the equation, $\bEMF$ is expanded in terms of the mean field and its derivatives \cite{Moffatt1978},
\begin{equation}
    \mathcal{E}_i = \alpha_{ij} \mean{B}_j - \eta_{ij} \left( \nabla \times \mean{\bB} \right)_j + \ldots
\end{equation}
In the isotropic case, this reduces to $\bEMF = \alpha \mean{\bB} - \eta_\mathrm{t} \nabla \times \mean{\bB}$, where the coefficient $\alpha$ describes the $\alpha$ effect and $\eta_\mathrm{t}$ is the turbulent diffusivity.
In the first-order smoothing approximation (FOSA) \cite{Steenbeck1966, Moffatt1978}, $\alpha \approx -\tau \mean{\boldsymbol{u} \cdot \nabla \times \boldsymbol{u}}/3$ and $\eta_\mathrm{t} \approx \tau \mean{\boldsymbol{u}^2}/3$, where $\tau$ is the correlation time of the turbulence. The $\alpha$ effect is thus proportional to the kinetic helicity.

FOSA, however, is only valid for small Strouhal numbers or small $\Rm$, which is not the case in the ISM. 
Recent work therefore measures the transport coefficients directly in simulations. In the test-field method, additional induction equations for a set of test fields are solved alongside the simulation \cite{Schrinner2005, Schrinner2007}. The iterative removal of sources (IROS) method instead determines $\alpha_{ij}$ and $\eta_{ij}$ from the EMF in post-processing and can be applied to any existing simulation \cite{Bendre2024}. 
\textcite{Bendre2024} used this approach for local simulations of the stratified, supernova-driven ISM with shear. A mean-field model with the measured coefficients reproduces the time evolution of both the magnetic energy and the mean field in the simulations, which gives some confidence that mean-field theory can be applied to galaxies.

\subsubsection{Selected open questions}

\textit{Catastrophic quenching.} Magnetic helicity is conserved in ideal MHD and, at high $\Rm$, can only be dissipated slowly by resistivity. When the $\alpha$ effect produces a large-scale helical field, small-scale helicity of the opposite sign builds up and reduces $\alpha$. In closed or periodic domains one finds
\begin{equation}
    \alpha = \frac{\alpha_0}{1 + \Rm\, \mean{B}^2 / B_\mathrm{eq}^2},
\end{equation}
so the $\alpha$ effect is quenched once $\mean{B} \approx B_\mathrm{eq}\, \Rm^{-1/2}$, a negligible value for galactic $\Rm$ \cite{CattaneoHughes1996}; further growth then proceeds only on the resistive timescale. Helicity fluxes, for example through galactic outflows, could remove the small-scale helicity \cite{BrandenburgSandin2004}, but this still has to be shown in high-resolution global models with realistic boundary conditions.

\textit{Growth time.} The growth rate of the $\alpha\Omega$ dynamo is set by the $\alpha$ effect, the shear rate $S = r\,\mathrm{d}\Omega/\mathrm{d}r$, and turbulent diffusion,
\begin{equation}
    \gamma \approx \sqrt{\frac{|\alpha S| k}{2}} - \eta_\mathrm{t} k^2,
\end{equation}
where $k$ is the wavenumber of the mean field. 
For the Milky Way, this gives e-folding times of about 0.5\,Gyr \cite{BrandenburgNtormousi2023}. Amplifying a Biermann seed of $10^{-20}$\,G to $\mu$G strength would then take about 32 e-foldings, longer than the age of the Universe, and even a 1\,nG seed would need several Gyr. This is difficult to reconcile with the ordered magnetic fields observed at $z = 2.6$ and $5.6$. 
One possibility is that the much faster small-scale dynamo first produces a strong random field, which the large-scale dynamo then orders. 
Modeling both dynamos together is numerically demanding, but simulations of helically forced turbulence indicate that they act as a single unified dynamo, in which the large-scale field keeps growing while the small-scale field saturates \cite{Bhat2016}.

\subsection{Small-scale dynamo}

\begin{figure}
    \centering
    \includegraphics[width=\columnwidth]{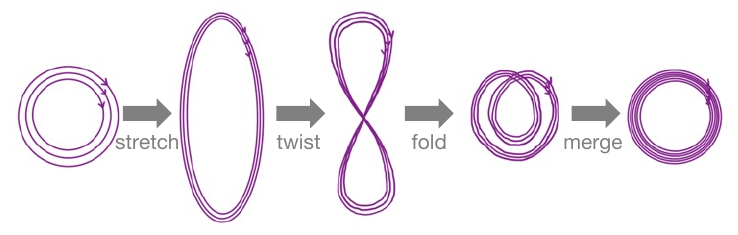}
    \caption{Schematic of the small-scale dynamo. 
    Repeated random stretching, twisting, folding, and merging of flux tubes by turbulent eddies amplify the field exponentially. 
    The growth rate is set by the eddies at the viscous scale, which have the shortest turnover time.}
    \label{fig:SSD}
\end{figure}

In a turbulent flow, kinetic energy is injected at a large scale and cascades through the inertial range to the viscous scale, where it is dissipated. 
The eddies across this range randomly stretch, twist, and fold magnetic field lines and thereby amplify the field, even without helicity or rotation; this is the small-scale dynamo \cite{Kazantsev1968, KulsrudAnderson1992} (Fig.~\ref{fig:SSD}).

\subsubsection{Phases of the small-scale dynamo}

\textit{Kinematic phase.} As long as the field is too weak to act back on the flow, it grows exponentially. 
The growth rate is set by the eddies with the shortest turnover time, i.e.~those at the viscous scale. 
For a velocity scaling $U_\ell \propto \ell^\vartheta$, the Kazantsev model gives \cite{Kazantsev1968, Schober2012}
\begin{equation}
    \gamma \propto \frac{U_L}{L}\, \Rey^{(1-\vartheta)/(1+\vartheta)},
\end{equation}
so $\gamma \propto \Rey^{1/2}$ for Kolmogorov turbulence ($\vartheta = 1/3$) and $\gamma \propto \Rey^{1/3}$ for Burgers turbulence ($\vartheta = 1/2$). 
The magnetic energy peaks at the resistive scale, which becomes smaller with increasing $\Rm$. 
The dynamo only works above a critical magnetic Reynolds number $\Rmc$, which is of order $10^2$ for Kolmogorov turbulence but increases for compressible turbulence \cite{Schober2012, Federrath2011}. 
Simulations of forced turbulence agree with these results \cite{Haugen2004, Schekochihin2004} and show that growth rates are lower in supersonic turbulence \cite{Federrath2011}. 
Because $\Rey$ in the ISM is so large, the kinematic phase is very short, and seed fields are quickly amplified on small scales.

\textit{Nonlinear phase.} Once the Lorentz force becomes important on the viscous scale, the smallest eddies can no longer amplify the field, and successively larger and slower eddies take over. 
The magnetic energy then grows as a power law, $E_\mathrm{M} \propto t^{2\vartheta/(1-\vartheta)}$, i.e.~linearly for Kolmogorov and quadratically for Burgers turbulence \cite{Schekochihin2004, Beresnyak2012, Schleicher2013}. 
\textcite{Kriel2025} recently measured this phase systematically in high-resolution simulations of sub- and supersonic turbulence and confirmed the analytically predicted scaling laws.

\textit{Saturation.} The dynamo saturates when the effective magnetic Reynolds number of the eddies that still amplify the field has dropped to $\Rmc$ \cite{Subramanian1999}. Combined with the Kazantsev model, this gives a ratio of magnetic to kinetic energy of several tens of percent for Kolmogorov turbulence but only a few percent for Burgers turbulence \cite{Schober2015}, in agreement with simulations \cite{Federrath2011}.

\subsubsection{Selected open questions}

The main open question is the saturation level at the very high $\Rey$ and $\Pm$ of the ISM, i.e.~how close the small-scale field comes to equipartition with the turbulence. It is also unclear how the dynamo behaves in a multiphase medium driven by supernovae, where the turbulence is neither homogeneous nor isotropic, and whether a strong small-scale field helps or hinders the large-scale dynamo.

\subsection{Dynamos in astrophysical models}

In semi-analytical models of young galaxies, we found that the small-scale dynamo driven by supernova turbulence saturates within a few to some tens of Myr \cite{Schober2013}.
Local simulations of the supernova-driven ISM \cite{Balsara2004, Gent2023} include its multiphase structure and vertical stratification, and \textcite{Gent2021} showed that the small-scale dynamo operates efficiently in such simulations if the resolution is high enough. 
Global simulations of isolated galaxies \cite{RiederTeyssier2016, Ntormousi2020} find fast small-scale amplification followed by slower growth of the ordered field. 
Cosmological simulations \cite{MartinAlvarez2022, Pakmor2024} also include accretion and mergers. 
In these, the growth of the field depends strongly on resolution, and near-equipartition fields at high redshift are only obtained when the small-scale dynamo is resolved \cite{MartinAlvarez2022}. 
All of these simulations are still far from the Reynolds numbers of real galaxies, so it is not clear whether their magnetic properties are converged.

\section{Observational benchmarks}
\label{sec:benchmarks}

Below, I give a brief personal assessment of how well current theory agrees with observations.

\textit{Strength and structure.} This is where current theory is most successful.
Near-equipartition field strengths in nearby galaxies \cite{Beck2015} follow naturally from a saturated small-scale dynamo combined with a large-scale dynamo, and modern simulations reproduce them. The dominance of axisymmetric over bisymmetric fields \cite{BeckWielebinski2013} favors a dynamo over a wound-up primordial field, and mean-field models broadly reproduce the observed pitch angles \cite{VanEck2015}. 
Radial profiles and the ratio of turbulent to mean field, however, remain sensitive to the treatment of turbulence, feedback, and outflows and cannot yet be reliably predicted.

\textit{Global galaxy properties.} The tight correlation between radio and far-infrared emission \cite{Yun2001} links the magnetic field to the star formation rate, as expected for a dynamo driven by supernova turbulence. Models with small-scale dynamo fields reproduce the correlation and its observed dependence on redshift and stellar mass \cite{Schober2023}.
Galactic winds, seen for example in the CHANG-ES sample of edge-on galaxies \cite{Krause2020}, carry magnetic fields into the halo and could provide the helicity fluxes needed against catastrophic quenching. How the field depends quantitatively on rotation, shear, and turbulence in individual galaxies is still not well understood.

\textit{Evolution.} The young Universe provides the sharpest test. Ordered kpc-scale fields at $z = 2.6$ \cite{Geach2023} and $z = 5.6$ \cite{Chen2024} show that such fields existed within about 1\,Gyr after the Big Bang. The small-scale dynamo readily explains the rapid amplification of random fields, but ordering on kpc scales this early is a genuine challenge: it requires a large-scale dynamo faster than the classical $\alpha\Omega$ estimate, efficient ordering of the small-scale field by shear and compression, for example in mergers, or both. Deciding between these options requires more high-redshift galaxies observed with ALMA and Faraday rotation measurements with the SKA and its precursors, which can distinguish coherent from anisotropic fields.

\section{Conclusions}
\label{sec:conclusions}

Magnetic fields are observed in virtually all nearby star-forming galaxies, and neither compression nor winding of seed fields can explain them. 
The leading theory combines a fast small-scale dynamo, which builds up random fields, with a slower large-scale dynamo, which orders them. 
Ordered kpc-scale fields at redshifts up to $z \approx 5.6$ challenge this slow ordering and offer a new handle on galactic dynamos. 
Gamma-ray astronomy both contributes to and depends on this picture: blazar observations indicate that even cosmic voids are magnetized, while the spread between Galactic field models sets systematic uncertainties for cosmic-ray and gamma-ray studies.

\section*{Acknowledgements}
I thank the organizers of the 9th Heidelberg Gamma-Ray Symposium for the invitation and a stimulating meeting.
I acknowledge funds from the Deutsche Forschungsgemeinschaft (DFG, German Research Foundation) under Germany’s Excellence Strategy – EXC 3037 – 533607693.

\printbibliography[title={References}]

\end{document}